\documentclass[acmsmall,screen,nonacm]{acmart}
\IfFileExists{libertine.sty}{}{\usepackage[T1]{fontenc}\usepackage{lmodern}}
\hypersetup{keeppdfinfo=true}
\usepackage{amsmath,booktabs,graphicx,multirow}
\usepackage{placeins}
\usepackage{tikz}
\usepackage{xspace}
\usetikzlibrary{arrows.meta,positioning,shapes.geometric}

\newcommand{\QFNRA}{\textsc{QF\_NRA}\xspace}
\newcommand{\QFLRA}{\textsc{QF\_LRA}}
\newcommand{\R}{\mathbb{R}}
\newcommand{\Q}{\mathbb{Q}}
\newcommand{\Z}{\mathbb{Z}}
\newcommand{\N}{\mathbb{N}}
\newcommand{\supp}{\operatorname{supp}}
\newcommand{\ite}{\ensuremath{\operatorname{ite}}}
\newcommand{\sat}{\textsc{Sat}}
\newcommand{\unsat}{\textsc{Unsat}}
\newcommand{\decline}{\textsc{Decline}}
\newcommand{\ours}{\textsc{STEERER}}

\theoremstyle{plain}
\newtheorem{theorem}{Theorem}
\newtheorem{lemma}[theorem]{Lemma}
\newtheorem{proposition}[theorem]{Proposition}
\theoremstyle{definition}

\theoremstyle{remark}

\title{Structural Specialization for Nonlinear Real Arithmetic Constraint~Solving}

\author{Bingzhe Zhou}
\email{bingzhezhou@smail.nju.edu.cn}
\affiliation{%
  \institution{Nanjing University}
  \city{Nanjing}
  \country{China}}

\author{Zenan Li}
\email{lizn@smail.nju.edu.cn}
\affiliation{%
  \institution{Nanjing University}
  \city{Nanjing}
  \country{China}}

\author{Yuan Yao}
\email{y.yao@nju.edu.cn}
\affiliation{%
  \institution{Nanjing University}
  \city{Nanjing}
  \country{China}}

\author{Taolue Chen}
\email{taolue.chen@gmail.com}
\affiliation{%
  \institution{Birkbeck, University of London}
  \city{London}
  \country{United Kingdom}}

\author{Feng Xu}
\email{xf@nju.edu.cn}
\affiliation{%
  \institution{Nanjing University}
  \city{Nanjing}
  \country{China}}

\author{Xiaoxing Ma}
\email{xxm@nju.edu.cn}
\affiliation{%
  \institution{Nanjing University}
  \city{Nanjing}
  \country{China}}

\renewcommand{\shortauthors}{Bingzhe Zhou et al.}



\begin{document}
\begin{abstract}
Quantifier-free nonlinear real arithmetic (\QFNRA) arises in many application domains including program analysis and verification, and efficiently solving \QFNRA formulas remains challenging. Although modern SMT solvers have attempted to avoid exhaustive algebraic decomposition, they may still require expensive general-purpose nonlinear reasoning.
However, the algebraic reasoning required to decide a formula is not determined by its nonlinear syntax alone.
We present \ours{}, which exploits polynomial structure and variable-domain restrictions through structural specialization. First, bounded algebraic construction exploits polynomial exponent structure to search for exact algebraic models and positivity-based refutations without invoking a general nonlinear search procedure. Second, domain-guided whole-goal linearization exploits necessary binary and fixed-value domains to eliminate nonlinear products, delegating a formula to a linear solver only when the entire transformed goal is Boolean--linear. Constructed answers are validated against the complete goal, while accepted transformations preserve satisfiability and support model recovery. Both procedures operate under bounded work limits, with unresolved goals retained for general nonlinear solving.
We implement \ours{} in Z3 and evaluate it on 11,229 instances from five \QFNRA{} benchmark families. Against Z3, Z3-GEX, Z3-alpha, Yices2, and cvc5 at cutoffs of 60, 300, and 600 seconds, \ours{} solves more instances overall and reduces overall PAR2, a timeout-penalized runtime metric, by 48.25--75.62\%.

\end{abstract}
\maketitle

\section{Introduction}
\label{sec:intro}

Polynomial constraints over real variables arise in a broad range of applications, including program analysis, verification and synthesis, as well as verification of hybrid and control systems~\cite{BT18,cimatti2018incremental,borralleras2012linearization}. Such constraints may originate from nonlinear relationships in the modeled systems or from the reasoning required to establish their properties. In particular, even when the underlying programs involve only linear arithmetic, encoding verification and synthesis obligations can introduce nonlinear constraints~\cite{leike2015ranking}. Many of these problems can be expressed as formulas in quantifier-free nonlinear real arithmetic (\QFNRA), which combines polynomial equalities and inequalities over real variables using Boolean connectives. Efficiently deciding the satisfiability of these formulas is therefore important across these application domains.

To date, considerable progress has been made in efficiently solving \QFNRA formulas.
Among them, a classical approach
is cylindrical algebraic decomposition (CAD)~\cite{collins1975cad}, which decomposes the real space into sign-invariant cells. However, CAD can require expensive projection and real-root isolation~\cite{collins2002interval}. Modern solvers avoid constructing a complete decomposition whenever possible. NLSAT performs algebraic reasoning only as needed during search and uses conflict explanations to prune infeasible regions~\cite{jovanovic2012solving}; cylindrical algebraic covering similarly constructs local coverings of infeasible regions on demand~\cite{cac2021}; other approaches use refinable linear approximations to postpone expensive nonlinear reasoning~\cite{kremer2022cooperating}. Although these approaches differ in mechanism, they share a common goal: avoiding unnecessary general nonlinear reasoning. Nevertheless, in many cases, solving nonlinear constraints still requires costly general-purpose algebraic reasoning~\cite{jovanovic2012solving,kremer2022cooperating}.

\smallskip
\noindent\textbf{Our insight.}
The nonlinear syntax of a formula does not necessarily reflect the algebraic reasoning needed to decide it. Some formulas admit an exact model or refutation through restricted algebraic reasoning, without
requiring general multivariate search. In others, nonlinear products arise from encoding discrete choices as real variables, and necessary domain constraints can expose an equisatisfiable Boolean--linear problem.

We refer to this principle as \emph{structural specialization}: exploiting the structure of nonlinear formulas to replace general nonlinear search with specialized exact reasoning whenever possible.
In particular, structural specialization creates two requirements.
First, a specialized result must be sound for the complete formula: an algebraically constructed assignment must satisfy the entire goal, while a transformed goal must preserve satisfiability and support model recovery. Second, specialization itself must be inexpensive enough that unsuccessful attempts do not consume the budget required by general nonlinear solving.  Section~\ref{sec:example} illustrates both forms of specialization and their associated correctness requirements.

\smallskip
\noindent\textbf{Our work.}
We introduce \ours{} (\textbf{ST}ructural sp\textbf{E}cialization for nonlin\textbf{E}ar \textbf{RE}al a\textbf{R}ithmetic), which realizes structural specialization through two complementary procedures.
\emph{Bounded algebraic construction} exploits polynomial exponent structure to search for exact algebraic models and positivity-based refutations, with constructed results validated against the complete goal.
\emph{Domain-guided whole-goal linearization} uses necessary domain restrictions to rewrite nonlinear products exactly and commits the transformation only when the complete goal has become Boolean--linear, with model recovery for the original query.
If a specialization attempt is inconclusive, the solver retains
the current goal and proceeds to subsequent solving stages
if time remains.

We implement \ours{} on top of Z3~\cite{z32008} and evaluate it on 11,229 instances from five \QFNRA{} benchmark suites~\cite{smtlib2016} including meti-tarski, hycomp, LassoRanker, MBO, and Pine. During evaluation, we observe that the structures targeted by the two specialization techniques occur systematically in LassoRanker and MBO. For example, all 821 LassoRanker instances contain nonlinear products involving necessarily binary-valued real variables, and whole-goal rewriting reduces 744 of these instances (90.62\%) to \QFLRA{} formulas. Similarly, 403 of 405 MBO instances exhibit the positive-domain, single-equation structure amenable to bounded algebraic construction (Section~\ref{sec:syntax-opportunities}).

We compare \ours{} against Z3~\cite{z32008}, Z3-GEX~\cite{smtcomp2026participants}, Z3-alpha~\cite{lu2024z3alpha}, Yices2~\cite{dutertre2014yices}, and cvc5~\cite{barbosa2022cvc5} under time limits of 60, 300, and 600 seconds. \ours{} solves more instances overall than any baseline at each time limit. Across these comparisons, it achieves a 48.25--75.62\% reduction in overall PAR2, which penalizes timeouts by assigning them twice the time limit (Section~\ref{sec:performance}). Ablation studies quantify the individual contributions of our two complementary procedures (Section~\ref{sec:ablation}).

\smallskip
\noindent\emph{Summary.}
This paper makes three main contributions:
\begin{itemize}
\item \textbf{Bounded algebraic construction.}
We introduce a procedure that exploits polynomial structure to construct candidate algebraic models via univariate root isolation and to discover positivity-based refutations. All candidates are validated against the complete goal before an answer is accepted.

\item \textbf{Domain-guided whole-goal linearization.}
We introduce an exact transformation that exploits necessary binary domains and fixed rational values to eliminate nonlinear products. The transformed goal is delegated to a linear solver only if all nonlinear arithmetic has been eliminated, with a model converter ensuring recovery of models of the original query.

\item \textbf{Implementation and evaluation.}
We implement both specialization techniques in \ours{}, an SMT solver built on Z3, and evaluate it on 11,229 instances from five \QFNRA{} benchmark suites. The results demonstrate the superior performance of \ours{}. %
\end{itemize}

\smallskip
\noindent\emph{Roadmap.}
Section~\ref{sec:example} illustrates the two forms of structural specialization with motivating examples.
Section~\ref{sec:background} introduces the necessary background.
Section~\ref{sec:method} presents the design and correctness arguments of \ours{}.
Section~\ref{sec:evaluation} evaluates specialization opportunities, overall performance, and component contributions.
Section~\ref{sec:related} discusses related work, and
Section~\ref{sec:conclusion} concludes.

\section{Motivating Examples}
\label{sec:example}

We illustrate two forms of structural specialization with simple
\QFNRA{} formulas. The first constructs an exact algebraic model
through univariate root isolation. The second exploits a necessary
domain restriction to eliminate nonlinear arithmetic from the
entire formula.

\subsection{Exact Algebraic Model Construction}
\label{sec:motivation-root}

Consider the formula
\[
F_{\mathrm{root}}(x,y)
\equiv x>0 \land y>0 \land x^2+y^2=3.
\]
Let $f(x,y)=x^2+y^2-3$. We look for a satisfying assignment
without performing a general multivariate nonlinear search.

At the rational point $a=(1,1)$, we have $f(a)=-1$.
Increasing $x$ while keeping $y$ fixed increases the
contribution of $x^2$, suggesting a search for an
opposite-sign point in this direction.
Indeed, at $b=(2,1)$, we obtain $f(b)=2$.
Since $f$ changes sign between $a$ and $b$, its
restriction to the connecting line segment has a root.
Parameterizing the segment gives
\[
(x,y) = (1+t,1), \enspace 0\leq t\leq 1,
\qquad q(t) = f(1+t,1)=(1+t)^2-2.
\]
The univariate polynomial $q$ has an exact root
$\rho=\sqrt{2}-1$ in $(0,1)$, yielding the assignment
\(
(x,y)=(1+\rho,1)=(\sqrt{2},1),
\)
which satisfies $F_{\mathrm{root}}$.

This construction replaces a multivariate model search
with root isolation for a univariate polynomial.
The choice of direction is guided by polynomial structure,
while the resulting algebraic assignment is represented
exactly rather than approximated numerically.

Restricting the search to a line segment is not, however,
an equisatisfiable transformation: a satisfiable formula
may have no model on the selected segment.
Moreover, a root of one polynomial need not satisfy
the other constraints of a larger formula.
The constructed assignment must therefore be validated
against the complete goal. Failure to find a suitable
segment or root leaves the goal unresolved. This example illustrates one form of algebraic construction; our method also searches for positivity-based refutations using polynomial structure.

\subsection{Eliminating Nonlinearity with Binary Domains}
\label{sec:motivation-linear}

A different opportunity arises when a real-valued variable
encodes a discrete choice. Consider
\[
F_{\mathrm{lin}}(b,x)
\equiv
(b=0\lor b=1)\land x>0\land bx=2,
\]
where $b$ represents a binary choice but is declared
as a real variable.

Although $bx$ is a nonlinear term, the constraint
$b=0\lor b=1$ restricts $b$ to exactly two values.
Under this restriction,
\(
bx=\ite(b=1,x,0).
\)
The formula can therefore be rewritten as
\[
F_{\mathrm{lin}}
\equiv (b=0\lor b=1)\land x>0 \land\ite(b=1,x,0)=2 \equiv b=1\land x=2.
\]
The nonlinear product has disappeared without
approximating the formula or imposing an upper bound
on $x$. Unlike the preceding construction, this
rewrite preserves the complete solution set over
the original variables.

It is worth mentioning that the binary restriction must hold for the entire goal,
rather than only within a particular Boolean branch.
Furthermore, eliminating one product is insufficient
if other nonlinear terms remain. A linear solver can
be used only when the complete rewritten goal belongs
to the supported Boolean--linear fragment, with
model recovery preserved.

The two examples thus lead to different acceptance
conditions. Algebraic construction produces candidate
models that require validation against the complete
goal, whereas linearization requires a sound whole-goal
transformation. In \ours{}, both forms of specialization
operate under bounded work limits, with unresolved
goals retained for general nonlinear solving.

\section{Background}
\label{sec:background}

\subsection{Nonlinear Real Arithmetic}
\label{sec:background-nra}

Let $X=(X_1,\ldots,X_n)$ be a vector of real variables, and let
$\Q[X]$ denote the set of polynomials over $X$ with rational coefficients.
A \QFNRA{} formula is a quantifier-free Boolean combination of atomic
constraints of the form $p\bowtie0$, where $p\in\Q[X]$ and
$\bowtie\in\{=,\ne,<,\le,>,\ge\}$~\cite{smtlib2016}.

The formula may also contain native Boolean variables, which are distinct
from real variables constrained to $\{0,1\}$.
An assignment maps each real (resp. Boolean) variable to a real (resp. truth) value. It is a \emph{model} of a formula if it satisfies
the formula. In particular, a \emph{rational model} assigns rational values to all real variables.

We write a polynomial as a sum of distinct monomials
\[
 p(X)=\sum_{\alpha\in\operatorname{supp}(p)}c_\alpha X^\alpha,
 \qquad X^\alpha=\prod_{i=1}^n X_i^{\alpha_i},
\]
where $\alpha\in\N^n$ is an exponent vector, with
$\N=\{0,1,\ldots\}$, and $c_\alpha\in\Q\setminus\{0\}$ is its coefficient.
The \emph{support} $\operatorname{supp}(p)$ is the set of exponent vectors
with nonzero coefficients.
The positive and negative supports partition $\operatorname{supp}(p)$ according to the
sign of $c_\alpha$. On the strictly positive orthant, every monomial
$X^\alpha$ is positive, so the sign of each term is fully determined by its
coefficient.

A variable's declared sort (such as Real or Boolean) does not specify all restrictions on its value.
For example, a formula may constrain a real variable to a fixed rational
value or a finite set of rational values. A domain constraint $D(x)$ is
\emph{necessary} for a formula $F$ if $F\models D(x)$, that is, every
model of $F$ satisfies $D(x)$. A restriction occurring in one disjunct
need not be necessary for the whole formula: for example,
$(x=0\lor y=1)\not\models x=0$.
Note that an interval bound does not establish a binary domain: $0\leq x\leq1$
admits values such as $x=1/2$, whereas $x=0\lor x=1$ permits only the
two endpoints.

It is well known that for nonlinear arithmetic, rational coefficients do not guarantee a rational model: $x^2=2$ has
rational coefficients, but its solutions $\pm\sqrt{2}$ are irrational.
A satisfying assignment may therefore require (irrational) algebraic values.
A real algebraic number can be represented by a nonzero univariate
polynomial over $\Q$ and a rational interval containing that root and no
other real root of the polynomial. For instance, $\sqrt{2}$ can be represented by $z^2-2$ together with
$(1,2)$. Exact arithmetic determines whether a
polynomial evaluated at algebraic values is negative, zero, or positive;
a numerical approximation close to zero does not establish an exact
equality.

Linear real arithmetic is a restricted fragment of this setting.
A linear arithmetic term is an affine expression in the real variables
with rational coefficients. \QFLRA{} formulas consist of arbitrary Boolean
combinations of linear arithmetic constraints, possibly including native
Boolean variables. As a convention, we also permit \ite{} terms whose conditions and
branches use only Boolean and linear-real operations. Such terms need not
be globally affine: eliminating the conditionals by case distinctions
yields a Boolean combination of affine constraints. We refer to this
fragment, including its conditional expressions, as \emph{Boolean--linear}.

\subsection{SMT Solving for NRA}
\label{sec:background-smt}
An SMT query asks whether a given \QFNRA{} formula is satisfiable.
A \sat{} answer indicates that a model exists, whereas an \unsat{} answer
indicates that no model exists. Because polynomial constraints may be
combined by Boolean connectives, the Boolean and arithmetic requirements
must be satisfied by a common assignment. In particular, a model of one
equation need not satisfy the entire query.
An \textsc{Unknown} result is inconclusive and makes no satisfiability
claim. Resource exhaustion, including a timeout, is one possible reason
for obtaining no decision.

A classical approach to solving NRA formulas is cylindrical algebraic
decomposition (CAD)~\cite{collins1975cad}. A sign-invariant CAD partitions
real space into cells on which the polynomials in the formula have
constant signs. For fixed values of the native Boolean variables, a
sample point in each cell determines the formula's truth throughout
that cell. Projection constructs lower-dimensional polynomial sets,
and lifting uses real-root isolation to construct the cells. The cost
of root isolation depends on polynomial degree, coefficient bit lengths,
and root separation.

Rather than constructing a complete decomposition, NLSAT uses
CAD-based algebraic explanations within a conflict-driven search for a
satisfying assignment~\cite{jovanovic2012solving}. It coordinates Boolean
and arithmetic reasoning through candidate assignments, conflict
learning, and nonchronological backtracking. MCSAT generalizes model-based
theory reasoning within a conflict-driven calculus~\cite{mcsat2013}.

\subsection{Goal Transformations and Model Recovery}
\label{sec:model-recovery}

SMT solvers routinely simplify and transform formulas before or during search. Two formulas are \emph{equisatisfiable} if either both are satisfiable or neither is. While equisatisfiability preserves the \sat{}/\unsat{} result, returning a model for the original formula additionally requires model reconstruction.

Let $F$ denote the original NRA query and $G$ the current solving goal, interpreted as the conjunction of its assertions. We write $\operatorname{Mod}(F)$ and $\operatorname{Mod}(G)$ for their respective sets of models. In our setting, $G$ is maintained equisatisfiable with $F$, together with a \emph{model converter}
\[
K:\operatorname{Mod}(G)\to\operatorname{Mod}(F),
\]
which reconstructs a model of the original query from a model of the current goal.

A subsequent transformation from $G$ to $H$ must likewise preserve satisfiability and provide a converter
$\mu:\operatorname{Mod}(H)\to\operatorname{Mod}(G)$.
Model recovery then proceeds by composition:
\[
K\circ\mu:
\operatorname{Mod}(H)\longrightarrow\operatorname{Mod}(F).
\]
Thus, a \sat{} result requires model reconstruction through the corresponding converters, whereas an \unsat{} result transfers directly through equisatisfiability.

\section{Approach}
\label{sec:method}

\subsection{Overview}
\label{sec:method-contracts}

\begin{figure}[tbp]
\centering
\begingroup%
\definecolor{stfInk}{RGB}{43,51,61}%
\definecolor{stfBlue}{RGB}{46,81,111}%
\definecolor{stfGreen}{RGB}{0,0,0}%
\scalebox{.93}{%
\begin{tikzpicture}[
  x=1pt,y=.88pt,
  font={\fontsize{9}{10.5}\fontfamily{phv}\selectfont},
  text=stfInk,
  stf flow/.style={-{Stealth[length=3.5pt,width=3pt]},
    draw=stfBlue,line width=.75pt},
  stf retained/.style={draw=stfInk!72,line width=.65pt,
    dash pattern=on 2.5pt off 1.9pt},
  stf pending/.style={stf retained,-{Stealth[length=3.4pt,width=2.9pt]}},
  stf return/.style={draw=stfGreen,line width=.8pt},
  stf accepted/.style={stf return,-{Stealth[length=3.6pt,width=3.1pt]}},
  stf node/.style={draw=stfInk!48,fill=white,line width=.55pt,
    rounded corners=2pt,align=center,inner xsep=3pt,inner ysep=4pt},
  stf solver/.style={stf node,fill=stfInk!3},
  stf title/.style={font={\fontsize{9.2}{10.5}\fontfamily{phv}\bfseries\selectfont},
    text=stfBlue,align=center,inner sep=0pt},
  stf label/.style={font={\fontsize{8}{9.3}\fontfamily{phv}\selectfont},
    inner sep=1pt,fill=white,align=center},
  stf region/.style={draw=stfBlue!30,fill=stfBlue!3,line width=.6pt,
    rounded corners=3pt}
]

\path[stf region] (30,-75) rectangle (126,76);
\path[stf region] (184,-114) rectangle (298,76);

\node[align=center,inner sep=0pt,text width=23pt] (stfInput)
  at (11.5,0) {NRA\\query};
\node[stf node,draw=stfGreen,fill=stfGreen!6,
  text width=60pt,minimum height=29pt] (stfAnswer)
  at (390.5,0) {SAT / UNSAT};
\node[stf node,draw=stfInk!40,text=stfInk!80,text width=46pt,
  inner xsep=2pt,line width=.6pt,anchor=north,outer sep=0pt,
  minimum height=23pt,font={\fontsize{8.5}{10}\fontfamily{phv}\selectfont}] (stfUnknown)
  at (329,76) {UNKNOWN};

\node[stf title,text width=90pt,anchor=north] at (78,68)
  {Bounded algebraic\\construction};
\node[align=center,inner sep=0pt,text width=90pt,
  font={\fontsize{7.5}{9}\fontfamily{phv}\selectfont}] at (78,26)
  {Model or refutation};
\node[stf node,text width=82pt,minimum height=29pt] (stfCandidate)
  at (78,0) {Candidate search};
\node[stf node,text width=82pt,minimum height=29pt] (stfValidate)
  at (78,-47) {Exact validation};
\draw[stf flow] (stfInput.east) -- (stfCandidate.west);
\draw[stf flow] (stfCandidate.south) -- (stfValidate.north);

\node[stf solver,text width=36pt,minimum height=38pt,
  font={\fontsize{8.5}{10}\fontfamily{phv}\selectfont}] (stfEarly)
  at (155,0) {Early\\nonlinear\\search};
\draw[stf pending] (stfCandidate.east) -- (stfEarly.west);
\draw[stf retained] (stfValidate.east) -- (128,-47) -- (128,0);
\fill[stfInk!72] (128,0) circle (1.15pt);

\node[stf title,text width=106pt,anchor=north] at (241,68)
  {Domain-guided\\whole-goal linearization};
\node[align=center,inner sep=0pt,text width=106pt,
  font={\fontsize{7.5}{9}\fontfamily{phv}\selectfont}] at (241,26)
  {Necessary 0/1 domains};
\node[stf node,text width=92pt,minimum height=30pt,
  font={\fontsize{9}{10.5}\fontfamily{phv}\selectfont}] (stfRewrite)
  at (241,0) {Rewrite products};
\draw[stf pending] (stfEarly.east) -- (stfRewrite.west);
\node[diamond,aspect=2.55,minimum width=102pt,minimum height=40pt,
  draw=stfBlue,line width=.7pt,fill=white,inner sep=0pt]
  (stfGate) at (241,-44) {};
\node[align=center,inner sep=0pt,
  font={\fontsize{8.1}{9.5}\fontfamily{phv}\selectfont}] at (stfGate)
  {Whole goal\\in QF\_LRA?};
\node[stf solver,text width=92pt,minimum height=27pt,
  font={\fontsize{9}{10.5}\fontfamily{phv}\selectfont}] (stfLinear)
  at (241,-92) {Linear solver};
\draw[stf flow] (stfRewrite.south) -- (stfGate.north);
\draw[stf flow] (stfGate.south) -- (stfLinear.north);
\node[stf label,fill=stfBlue!3,anchor=west] at (245,-71) {yes};

\coordinate (stfJoin) at (302,0);
\draw[stf retained] (stfGate.east) -- (302,-44);
\draw[stf retained] (stfLinear.east) -- (302,-92) -- (stfJoin);
\node[stf label,anchor=west,inner sep=.5pt] at (305,-37) {no};
\node[stf label,anchor=west] at (308,-78) {unresolved};

\node[stf solver,text width=36pt,minimum height=47pt,
  font={\fontsize{8.5}{10}\fontfamily{phv}\selectfont}] (stfFallback)
  at (329,0) {Nonlinear\\fallback\\[1.5pt]
    {\fontsize{7.5}{9}\selectfont Retained}\\[-1pt]
    {\fontsize{7.5}{9}\selectfont goal}};
\draw[stf pending] (stfRewrite.east) -- (stfFallback.west);
\fill[stfInk!72] (stfJoin) circle (1.15pt);
\draw[stf accepted] (stfFallback.east) -- (stfAnswer.west);
\draw[stf pending] (stfFallback.north) -- (stfUnknown.south);
\node[stf label,anchor=west] at (333,38) {unresolved};

\draw[stf return] (stfValidate.south) -- (78,-125);
\draw[stf return] (stfEarly.south) -- (155,-125);
\draw[stf return] (stfLinear.south) -- (241,-125);
\draw[stf accepted] (78,-125) -- (390.5,-125) -- (stfAnswer.south);
\foreach \xx in {78,155,241}
  \fill[stfGreen] (\xx,-125) circle (1.2pt);
\node[stf label,text=stfGreen,anchor=west] at (82,-120) {valid};
\node[stf label,text=stfGreen,anchor=west] at (159,-120) {solved};
\node[stf label,text=stfGreen,anchor=west] at (245,-120) {solved};
\node[stf label,text=stfGreen] at (333,-118) {accepted answer};

\end{tikzpicture}%
}%
\endgroup%
\caption{Solving workflow of \ours{}.
Dashed paths carry unresolved goals to subsequent
stages, while solid return paths indicate accepted
answers. Specialization attempts are bounded, and
unresolved goals remain available for general
nonlinear solving.}

\Description{A left-to-right framework begins with an input \QFNRA query. In the
algebraic construction region, polynomial structure guides candidate search,
whose output enters exact validation. If there is no candidate or validation fails, a dashed path carries
the unresolved query to early nonlinear search. That search either returns
an answer or continues to the linearization region. Necessary zero-or-one
domains guide product rewriting. A diamond tests whether the entire goal is
linear: yes leads to a linear solver; no leads to nonlinear fallback on the
retained goal. A declined rewrite bypasses the test, and an unresolved
linear solve also reaches fallback. All successful stages share an answer
exit; an unresolved fallback returns UNKNOWN. The legend distinguishes data
flow, unresolved-query continuation, and accepted answers.}
\label{fig:method-flow}
\end{figure}
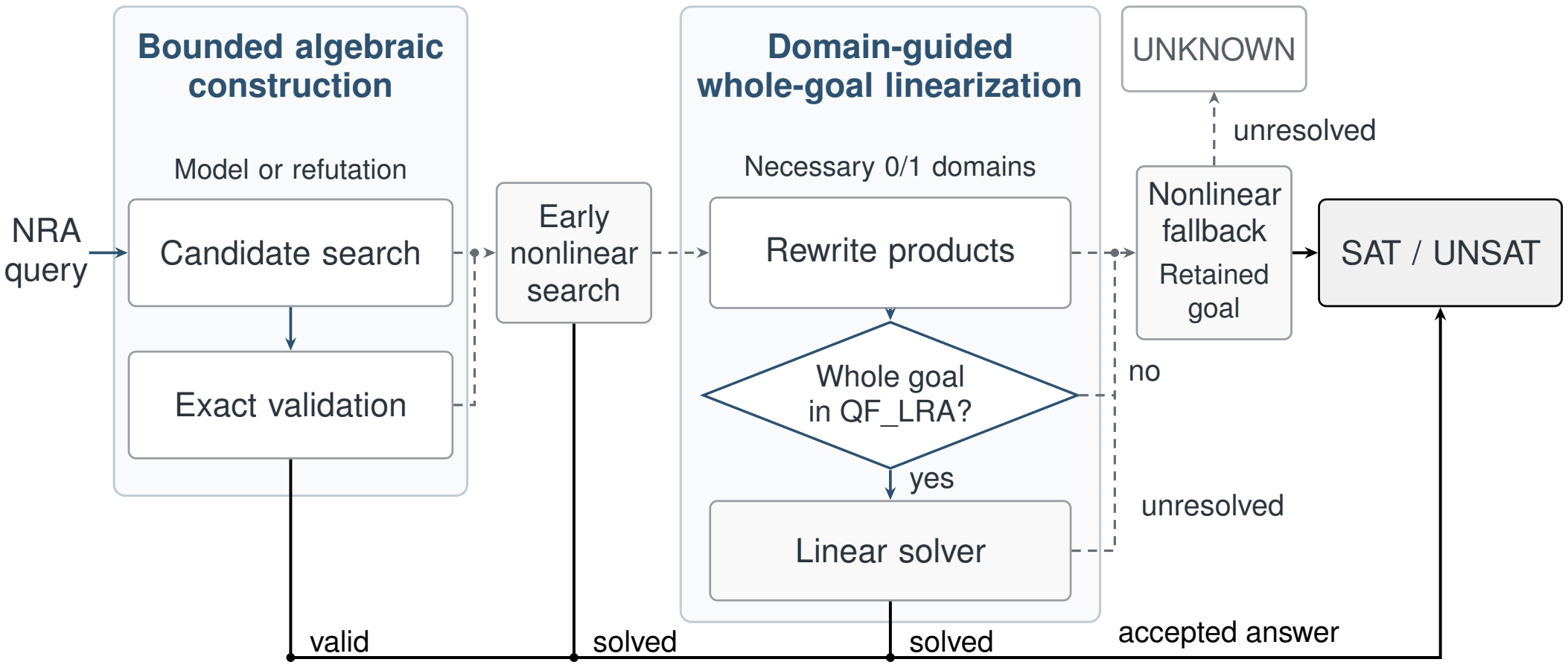

Figure~\ref{fig:method-flow} presents the solving workflow of \ours{}. The solver first attempts bounded algebraic construction. If no conclusive answer is obtained, the unresolved goal proceeds to early nonlinear search. Goals that remain unresolved are then considered for domain-guided whole-goal linearization. A linear solver is invoked
only if the entire transformed goal is Boolean--linear. If linearization fails or linear solving is inconclusive, the retained goal is passed to general nonlinear solving. Each stage may terminate with a conclusive answer, while subsequent stages are subject to the remaining query time budget.

Let $G$ be the current goal and let
$K:\operatorname{Mod}(G)\to\operatorname{Mod}(F)$ be its model converter
to the original query $F$ (cf. Section~\ref{sec:model-recovery}).
A specialization procedure returns the internal status $\decline$ if its
input is outside the supported cases or if it cannot produce a validated
answer or accepted transformation within its work limit. This status
makes no satisfiability claim: the procedure returns control without
committing a result and retains its input goal for subsequent stages.
The two paths have different acceptance conditions.

\smallskip
\noindent\emph{Exact validation of constructed answers.}
To establish satisfiability, a candidate assignment must satisfy all assertions of $G$ simultaneously, after which the model converter $K$ reconstructs a model of the original query $F$. To establish unsatisfiability, a refutation must derive a contradiction from constraints entailed by $G$. Hence, the search need not be complete, provided that any accepted answer is sound with respect to the entire goal. In particular, finding a root of an individual polynomial does not suffice to establish \sat{}.

\smallskip
\noindent\emph{Acceptance of linearized goals.}
To delegate a transformed goal $H$ to the linear solver, three conditions must be satisfied. First, $H$ must be equisatisfiable with $G$. Second, a model converter $\mu:\operatorname{Mod}(H)\to\operatorname{Mod}(G)$ must be available to reconstruct models of the original query through $K\circ\mu$. These two conditions ensure that \sat{}/\unsat{} results for $H$ remain valid for the original query. Third, the entire transformed goal must belong to the supported \QFLRA{} fragment; eliminating only some nonlinear products is insufficient.

\subsection{Bounded Algebraic Construction}
\label{sec:method-algebraic}

The algebraic construction module searches for a model represented by one real
algebraic parameter, or a refutation expressed as nonnegative weighted
squares and a strictly positive remainder. Both searches use polynomial
exponents to guide construction, building on subtropical methods and
positivity certificates~\cite{sturm2015subtropical,nalbach2023subtropical,sage2016,sonc2016,magron2023exactsonc}.
Neither requires a complete multivariate decomposition.

\smallskip
\noindent\emph{Recognized goals.}
The exponent-directed witness constructor requires necessary strict
positivity constraints and one effective equation $f=0$. It recognizes a
necessary equality directly, or extracts the equation from a necessary
disjunction when the positivity constraints rule out every other disjunct.
Other Boolean patterns cause it to return $\decline$. All variables used
by the construction must be strictly positive. The implementation parses
a bounded monomial syntax with integer coefficients; the algebraic
arguments below also apply to rational coefficients. Other witness
constructors retain their own recognizers.

On the other hand, the refutation constructor requires a necessary equation $p=0$ and
strict positivity of every variable used in its certificate. Its
recognizer accepts direct equalities only, without extracting equations
from disjunctions. A contradiction with these necessary constraints
refutes the whole goal, irrespective of its other assertions.

\smallskip
\noindent\emph{Finding an opposite-sign endpoint.}
Using the polynomial notation in Section~\ref{sec:background}, we first
evaluate $f$ at the all-ones point $\mathbf{1}$. If $f(\mathbf{1})=0$, the point is passed to whole-goal validation as a candidate model. Otherwise, we negate $f$ if necessary to ensure that $f(\mathbf{1})>0$. Let $S_+$ and $S_-$ denote the positive and negative supports of the resulting polynomial, respectively. For each negative exponent vector $\alpha\in S_-$, we seek an integer direction $w\in\Z^n$ along which the corresponding monomial dominates all positive monomials, i.e.,
\begin{equation}
 w\cdot\alpha > w\cdot\beta
 \quad\text{for every $\beta\in S_+$.}
 \label{eq:method-separation}
\end{equation}

Consider the points $b(j)=(2^{jw_1},\ldots,2^{jw_n})$. By the separation condition \eqref{eq:method-separation}, the target negative monomial grows faster than every positive monomial as $j\to\infty$. Moreover, all coordinates of $b(j)$ are positive rational numbers for integer $j$, even when some components of $w$ are negative.

\begin{lemma}%
\label{lem:method-direction-growth}
If~\eqref{eq:method-separation} holds, then $f(b(j))<0$ for all
sufficiently large integers $j$.
\end{lemma}
\begin{proof}

Divide $f(b(j))$ by $2^{j(w\cdot\alpha)}>0$. Each positive contribution
tends to zero, whereas the target contributes the fixed coefficient
$c_\alpha<0$. Every other negative contribution is nonpositive, so the
scaled value is eventually negative.
\end{proof}
Note that Lemma~\ref{lem:method-direction-growth} gives a direction for endpoint search, not a model or a
bound on the required $j$. Large coefficients may delay the sign change
beyond the search limits.

\medskip
\noindent\emph{Pruning separation attempts.} To avoid wasting search attempts on targets that cannot satisfy the separation condition, we first apply a simple geometric test. If a target $\alpha\in S_-$ is the midpoint of two positive exponent vectors $\beta,\gamma\in S_+$, i.e., $\beta+\gamma=2\alpha$, no strictly separating direction can exist. Indeed, the separation condition would require
$
2w\cdot\alpha>w\cdot\beta+w\cdot\gamma
=w\cdot(\beta+\gamma)=2w\cdot\alpha,
$
a contradiction. Thus, the midpoint test efficiently eliminates certain infeasible targets without requiring a general convex-hull membership test.

Targets rejected by the midpoint test count toward the scan limit but do not consume the separation-attempt budget. The test is itself subject to a probe budget; once this budget is exhausted, subsequent targets are still considered for separation search. (Rejecting a target only rules out the corresponding domination argument; it does not imply that the polynomial has no root.)

For each separation attempt, we initialize $w=0$ and iteratively cycle through $S_+$. If $w\cdot(\alpha-\beta)\leq0$, we update the direction by setting $w:= w+(\alpha-\beta)$. A complete pass with no updates yields a candidate separating direction.  %
We verify all inequalities in \eqref{eq:method-separation} using exact arithmetic. To control computational overhead, we impose both per-target and shared budgets on updates and dot-product computations. The search is therefore not required to converge or establish that no separating direction exists.

In our implementation, we examine at most 64 targets in lexicographic order, with a maximum of 16 separation attempts. Only the first successfully verified separating direction is used for endpoint search, which examines $j=1,\ldots,24$, subject to limits on coefficient and coordinate growth. Any endpoint at which the polynomial evaluates to zero or changes sign relative to the initial point is re-evaluated using the original equation. If the endpoint search fails, the procedure terminates without exploring alternative separating directions. %

\smallskip
\noindent\emph{Constructing and validating exact models.}
Given two rational points $a,b>0$ at which $f$ takes opposite signs, we restrict $f$ to the line segment joining them, i.e.,
\begin{equation}
 \theta(t)=a+t(b-a),\qquad q(t)=f(\theta(t)).
 \label{eq:method-affine}
\end{equation}
Since $q\in\Q[t]$ changes sign between $t=0$ and $t=1$, it has at least one root $\rho\in(0,1)$. %
Exact univariate root isolation provides an algebraic representation of $\rho$, which is used to construct the candidate assignment
$M(X_i)=a_i+\rho(b_i-a_i)$ for each coordinate $i$.
As an interior point of a line segment whose endpoints lie in the positive orthant, the resulting assignment also lies in the positive orthant.

All coordinates are constructed using the same isolated root $\rho$. Substituting the resulting affine expressions into the assertions of $G$ reduces arithmetic validation to exact polynomial sign evaluation at $\rho$, followed by evaluation of the Boolean structure. To ensure independent validation, the checker converts the assertions separately from the sparse polynomial used during search and verifies the entire goal, including any disjunction from which the equation was extracted. If an endpoint is itself a root, it undergoes the same whole-goal validation without requiring root isolation. If all assertions are satisfied, $M\models G$ and the model converter guarantees that $K(M)\models F$.

Note that restricting the search to a line segment does \emph{not} preserve satisfiability, as the segment may contain no model even when the original goal is satisfiable. The implementation considers only the first isolated interior root and does not explore alternative roots or directions if whole-goal validation fails. Consequently, exhausting the endpoint search, failing to isolate a suitable root or rejecting the resulting assignment leads to $\decline$ rather than \unsat{}.

\smallskip
\noindent\emph{Refutations by shared coefficient allocation.}
Consider either $p$ or $-p$. Recall that %
$S_+$ (resp. $S_-$)  denote the positive (resp. negative) supports of the chosen polynomial. Write $c_\beta>0$ for its positive coefficients and $-d_\alpha<0$ for its negative coefficients. The search attempts to cover the negative terms using monomial-weighted binomial squares. Note that positive coefficients are treated as shared resources: any portion allocated to one square is unavailable to the others.

For a negative term $-dX^\alpha$, choose $\beta,\gamma\in S_+$ such that
$\beta+\gamma=2\alpha$. Given a scale $L>0$ and an integer $r$, we define
\[
 \begin{split}
 B&=\frac{Ld}{2}\,2^r,\qquad
 C=\frac{Ld}{2}\,2^{-r},\qquad
 \lambda=\frac{Ld}{2}\,2^{-|r|},\\
 s&=2^{\max(r,0)},\qquad t=2^{\max(-r,0)},\qquad
 \eta=\min(\beta,\gamma),\\
 u&=(\beta-\eta)/2,\qquad v=(\gamma-\eta)/2.
 \end{split}
\]
Here, the minimum is taken componentwise. $\beta+\gamma=2\alpha$ implies that $\beta$ and $\gamma$ have the same parity in every coordinate, so $u,v$ are nonnegative integer vectors. Hence we have %
\begin{equation}
 BX^\beta+CX^\gamma-LdX^\alpha
 =\lambda X^\eta(sX^u-tX^v)^2.
 \label{eq:method-dyadic}
\end{equation}
The parameter $r$ controls how much is drawn from each positive term while leaving the negative term unchanged. In the implementation, we set $L=512$ and
$r\in\{-8,\ldots,8\}$. For integer input coefficients, this choice of scale eliminates the denominators arising from the dyadic ratios, although the identity in \eqref{eq:method-dyadic} remains valid for rational coefficients.

For each $\beta\in S_+$, initialize the remaining coefficient budget to $\ell_\beta=Lc_\beta$. A candidate pair $(\beta,\gamma)$ is feasible only if sufficient coefficients remain, i.e., $B\leq\ell_\beta$ and $C\leq\ell_\gamma$. Upon acceptance, the corresponding amounts are deducted from the shared coefficient budget. Let $P\subseteq S_-$ denote the set of covered negative exponents, and let $Q_\alpha$ be the accepted square associated with each $\alpha\in P$. The allocation preserves the invariant
\begin{equation}
 L\varepsilon p
 =\sum_{\alpha\in P}Q_\alpha
   +\sum_{\beta\in S_+}\ell_\beta X^\beta
   -L\sum_{\alpha\in S_-\setminus P}d_\alpha X^\alpha,
 \qquad \ell_\beta\geq0.
 \label{eq:method-ledger-invariant}
\end{equation}
where $\varepsilon\in\{-1,1\}$. %
This invariant accounts for both the remaining positive coefficients
and every negative term not yet covered.

The search processes negative exponents and positive candidates in
lexicographic order. For each pair $\alpha,\beta$, it computes $\gamma=2\alpha-\beta$ and checks whether $\gamma\in S_+$ and $\beta<\gamma$.
It then tests the integer parameters $r$ in the order $0,1,-1,\ldots,8,-8$, accepting the first feasible allocation without backtracking. (The search is bounded by 128 negative terms and two million pair probes.) Before this greedy allocation, a special case for a single negative term may yield a direct strict-positivity identity. Because the search is greedy and considers only a restricted set of ratios, it may fail even when a valid certificate exists.

\begin{proposition}[Soundness of coefficient-allocation refutations]
\label{prop:method-positivity}
Suppose $G\models p=0$ and $G$ entails strict positivity of every variable
used in the construction. Each feasible allocation step preserves
\eqref{eq:method-ledger-invariant}. If all negative terms are covered and
some residual coefficient is positive, the resulting identity has the
form
\begin{equation}
 L\varepsilon p=
 \sum_j\lambda_jX^{\eta_j}(s_jX^{u_j}-t_jX^{v_j})^2
 +\sum_\nu a_\nu X^\nu,
 \label{eq:method-positive-certificate}
\end{equation}
where all exponents are nonnegative integers, $\lambda_j>0$,
$a_\nu\geq0$, and some $a_\nu>0$. Such an identity establishes that
$G$ is unsatisfiable.
\end{proposition}
\begin{proof}
Initially, \eqref{eq:method-ledger-invariant} is the coefficient expansion
of $L\varepsilon p$. A feasible step replaces one negative term and the
two debited positive contributions by the equal square expression in
\eqref{eq:method-dyadic}; feasibility preserves nonnegative balances.
The invariant follows by induction. When $P=S_-$, its final negative sum
vanishes, yielding \eqref{eq:method-positive-certificate}.
Under the necessary positivity constraints, each weighted square is
nonnegative, and each residual monomial is positive. A positive residual
coefficient therefore makes $L\varepsilon p$ strictly positive,
contradicting $p=0$.
\end{proof}

Before returning \unsat{}, the checker independently verifies the identity, complete coverage of all negative terms, nonnegativity of the residual coefficients and strict positivity of the resulting polynomial under the constraints entailed by $G$. It also independently converts the operands of the original equation to ensure that the certificate applies to the equation in  $G$. Note that establishing nonnegativity alone is insufficient, as the squared terms may vanish. The final verification is independent of the greedy allocation strategy used to construct the certificate.

\subsection{Domain-Guided Whole-Goal Linearization}
\label{sec:method-lowering}

This procedure exploits necessary domain constraints to eliminate nonlinear products. The first pass rewrites these products without introducing new variables or changing the representation of existing ones. If the resulting goal is entirely linear, an optional second pass replaces binary-valued real variables with Boolean variables. If the second pass fails, the linearized goal produced by the first pass is retained.

\medskip
\noindent\emph{Recognizing necessary domains.} For a real variable $b$, define $D(b)\equiv(b=0\lor b=1)$.
We say that $b$ is \emph{necessarily binary} in $G$ if $G\models D(b)$.
Domain recognition is purely syntactic. The collector traverses the assertions of $G$, recursively descending through conjunctions but treating all other nodes as leaves. Each collected leaf is therefore entailed by $G$. From these leaves, the collector identifies fixed rational equalities and explicit two-point domain constraints of the form $D(b)$.

The collector ignores constraints that hold only within individual disjuncts and does not treat the continuous interval $[0,1]$ as a binary domain. So it may fail to recognize domains that require additional Boolean reasoning. A bounded scan first determines whether the goal contains a recognized necessary binary-domain constraint. The implementation proceeds only for precise goals expressed in the supported ground real-arithmetic and Boolean syntax, with proof and unsatisfiable-core generation disabled. Otherwise, the goal is left unchanged.

\medskip
\noindent\emph{Product rewriting.}
A necessary binary domain enables the following exact rewriting for any real-valued term $e$:
\begin{equation}
 D(b)\models b\cdot e=\operatorname{ite}(b=1,e,0).
 \label{eq:method-product}
\end{equation}
Similarly, a real variable necessarily fixed to a rational value can be replaced by that value in products. Neither transformation requires bounds on the other factor or introduces approximations or big-$M$ constraints. However, the rewritten term $e$ may itself remain nonlinear, and other assertions may still contain nonlinear products.

The procedure therefore operates on a private copy of $G$, iteratively collecting necessary domain constraints, rewriting products using these constraints and normalizing the entire goal. The domain and fixed-value constraints that justify the rewrites are retained unless removed by model-preserving normalization. In each iteration, necessary facts are collected from the current goal, rather than from individual Boolean branches or an earlier representation of the goal.

After each round, the procedure checks whether the entire transformed goal belongs to the supported \QFLRA{} fragment. Only when this check succeeds is the linearized goal $G_L$ committed. If rewriting reaches a fixed point while nonlinear arithmetic remains, or the work budget is exhausted, the working copy is discarded and the original goal is preserved. The implementation performs at most 16 rounds subject to a shared traversal budget.

We remark that linearization of finite-domain products without requiring bounds on the remaining factors has been studied previously~\cite{borralleras2012linearization}. Our approach exploits necessary binary-domain constraints to enable such rewrites and delegates the transformed goal to a linear solver only when all nonlinear arithmetic has been eliminated.

\medskip
\noindent\emph{Optional Booleanization.}
Although $G_L$ is linear, it may still represent discrete choices using real-valued variables. For each eligible non-fixed binary-valued real variable $b_i$, we introduce a distinct fresh Boolean variable $q_i$ and apply the substitution
\begin{equation}
 \sigma(b_i)=\operatorname{ite}(q_i,1,0),\qquad H=\sigma(G_L).
 \label{eq:method-boolean-substitution}
\end{equation}
The substitution replaces every occurrence of $b_i$, including those in its binary-domain constraints, which, as a result, become tautologies. Subsequent normalization exposes Boolean conditionals directly. Similar Booleanization and model-reconstruction techniques have been studied previously~\cite{bjorner2023incremental}.

This optional pass operates on a separate copy and is committed only after successful normalization, verification that the entire transformed goal belongs to the supported fragment and construction of a model converter. The converter reconstructs each original real variable $b_i$ from its corresponding Boolean $q_i$ before eliminating the fresh Boolean variables from the reconstructed model. Model completion provides values for variables no longer occurring in the final assertions. If Booleanization fails or is skipped, the procedure retains $H=G_L$ with the identity model converter on the original variables.

\begin{proposition}[Correctness of domain-guided linearization]
\label{prop:method-lifting}
Assume sound recognition of necessary facts and normalization that
preserves models over the relevant signature. For an accepted rewritten
goal $G_L$, we have $G_L\equiv G$ over the original signature.
Let $H$ be the accepted Booleanized goal, or $G_L$ when Booleanization
is not committed. Then $H$ is equisatisfiable with $G$, and the converter
$\mu$ maps every model of $H$ to a model of $G$.
\end{proposition}
\begin{proof}
In each rewrite round, every model of the current goal satisfies the
extracted premises. Equation~\eqref{eq:method-product} and fixed-value
substitution therefore preserve the values of the rewritten terms.
The premises remain constraints of the rewritten goal, so the same
equalities also apply in the reverse direction. Model-preserving
normalization and induction over the rounds give $G_L\equiv G$.

For Booleanization, let $M\models G_L$ and set $q_i$ to true exactly
when $M(b_i)=1$. Since $G_L\models D(b_i)$, the substituted term has
the same value as $b_i$, giving a model of $H$.
Conversely, from $M'\models H$, assign each original $b_i$ the value of
$\operatorname{ite}(q_i,1,0)$ in $M'$ and preserve all other original
interpretations. By substitution, this assignment satisfies every
assertion of $G_L$, and hence $G$. Normalization preserves these model
relations by assumption. If Booleanization is not committed, the result
follows directly from $H=G_L\equiv G$ with identity lifting.
\end{proof}

\medskip
\noindent\emph{Linear solving and model recovery.}
The linear frontend may perform further simplification and eliminate
variables. Let $T$ be its final goal and let
$\nu:\operatorname{Mod}(T)\to\operatorname{Mod}(H)$ be its converter.
The complete recovery chain is
\begin{equation}
 \operatorname{Mod}(T)
 \xrightarrow{\nu}\operatorname{Mod}(H)
 \xrightarrow{\mu}\operatorname{Mod}(G)
 \xrightarrow{K}\operatorname{Mod}(F).
 \label{eq:method-model-recovery}
\end{equation}
For a backend model $M\models T$, \ours{} returns $K(\mu(\nu(M)))$.
The frontend must restore any definitions needed by $\mu$ before the
binary reals are reconstructed. An \unsat{} result transfers through
equisatisfiability without a model. An unresolved linear attempt returns
control to general nonlinear search if query time remains.

\subsection{Bounded Integration and Correctness}
\label{sec:method-integration}

\noindent\emph{Work limits and cost.}
The algebraic searches impose limits on target inspection, separation effort, endpoint and coefficient growth, and allocation probes. Linearization similarly limits syntax traversal and rewrite rounds, as well as the time spent on subsequent linear solving. These budgets constrain the search for solutions or transformations without relaxing the correctness requirements for accepting them.

Despite these limits, the specialized procedures may still incur substantial computational costs. For a polynomial $f$ of total degree $d$, the univariate restriction $f(a+t(b-a))$ has degree at most $d$ and at most $d+1$ dense coefficient positions. However, multiple input monomials may contribute to each coefficient, while rational endpoints can increase coefficient bit lengths. Thus, reducing a multivariate problem to a single algebraic parameter does not necessarily make polynomial conversion or exact root isolation inexpensive.

Similarly, linearization does not eliminate the combinatorial complexity of discrete choices. With $k$ independent binary factors, there are $2^k$ possible assignments. Although Boolean and linear reasoning can prune the search space without explicitly enumerating these assignments, transforming a goal into \QFLRA{} does not, by itself, guarantee efficient solving.

\medskip
\noindent\emph{Fallback and query budget.}
Unsuccessful algebraic construction returns no conclusive answer, while unsuccessful transformation discards its working copy, leaving the original goal available for subsequent search. Cancellation is cooperative, so individual native operations may exceed their nominal phase budgets before returning control. Moreover, unsuccessful specialization consumes part of the overall query time budget. Consequently, retaining a general nonlinear fallback ensures that conventional solving remains available, but does not guarantee that every instance retains its original runtime or solved status.

\medskip
\noindent\emph{Soundness.}
The soundness argument relies on exact arithmetic, sound recognition of necessary facts, model-preserving normalization, sound preceding transformations and model converters, and sound backend solvers. Under these assumptions, every conclusive outcome is sound with respect to the original query: a constructed model is validated against the entire goal; an accepted positivity identity establishes a contradiction with a necessary equation, as shown in Proposition~\ref{prop:method-positivity}; and an accepted linear goal is equisatisfiable with the original goal by Proposition~\ref{prop:method-lifting}, with models reconstructed using \eqref{eq:method-model-recovery}. Results obtained through general nonlinear search rely on the soundness of the backend solver. A declined or unresolved attempt makes no logical claim. These arguments establish the soundness of the acceptance criteria, but do not constitute a mechanical verification of the implementation or guarantee completeness under time limits. Refutation identities are verified internally but are not exported as formal proofs.

\section{Evaluation}
\label{sec:evaluation}
We evaluate \ours{} against five SMT solvers on 11,229 NRA instances.
We report solved counts and runtime, examine how often the input formulas admit specialization, and measure the contribution of each component by ablation.

\subsection{Implementation and Experimental Setup}
\label{sec:experimental-setup}

\noindent\emph{Benchmarks.}
We use all 11,229 instances in the five largest \QFNRA{} families of
SMT-LIB~\cite{smtlib2016}: meti-tarski, hycomp, LassoRanker, MBO, and Pine. MBO and Pine abbreviate \texttt{20161105-Sturm-MBO} and \texttt{20200911-Pine}.
Table~\ref{tab:dataset-statistics} shows the statistics of each dataset. Note that the statistics are computed from the original formulas after expanding definitions, but before solver preprocessing or polynomial normalization.

\begin{table}[tbp]
\centering\small
\caption{Benchmark statistics. $N$ is the number of instances; $n$ counts free real variables in each formula, and $m$ counts distinct arithmetic atoms after expanding definitions. Mean $\alpha$ averages $m/n$ over instances with $n>0$. NL atoms is the pooled fraction of atoms with syntactic arithmetic degree above one.}
\label{tab:dataset-statistics}
\setlength{\tabcolsep}{3.5pt}
\begin{tabular}{l r rr r r r}
\toprule
Dataset & $N$ & Mean $n$ & Median $n$ & Mean $m$ & Mean $\alpha$ & NL atoms \\
\midrule
meti-tarski & 7,006 & 3.16 & 3.00 & 7.55 & 2.40 & 32.47\% \\
hycomp & 2,752 & 49.16 & 46.00 & 207.31 & 3.95 & 47.39\% \\
LassoRanker & 821 & 10298.34 & 1726.00 & 20453.40 & 2.22 & 15.08\% \\
MBO & 405 & 6.55 & 7.00 & 7.55 & 1.16 & 13.05\% \\
Pine & 245 & 4.05 & 4.00 & 12.10 & 2.99 & 19.16\% \\
\bottomrule
\end{tabular}

\end{table}

For each formula $i$, $n_i$ denotes the number of occurring free real variables, while $m_i$ denotes the number of distinct arithmetic atoms. Density is defined as $m_i/n_i$ and averaged over formulas with $n_i>0$. The two MBO instances with no free real variables are excluded from this average only. The NL atoms metric measures the proportion of arithmetic atoms across a dataset whose syntactic degree exceeds one.
The datasets vary substantially in formula size. LassoRanker contains an average of 10,298.34 real variables per instance, with a median of 1,726, compared with an average of just 6.55 for MBO.

\smallskip
\noindent\emph{Baselines}.
We compare \ours{} against five baseline solvers: Z3~\cite{z32008}, Z3-GEX~\cite{smtcomp2026participants}, Z3-alpha~\cite{lu2024z3alpha}, Yices2~\cite{dutertre2014yices}, and cvc5~\cite{barbosa2022cvc5}. Z3 is the unmodified codebase on which \ours{} is built, while the other four baselines correspond to their respective SMT-COMP 2026 submissions~\cite{smtcomp2026participants}. Z3 and Z3-alpha are based on Z3 4.16.0, whereas Z3-GEX is based on Z3 4.15.0. We use Yices2 2.7.0 and cvc5 \texttt{1.3.5.dev+smtcomp2026}, retaining their submitted single-query configurations, including the portfolio mode used by cvc5. All five baselines are evaluated on the same benchmark instances under the same resource limits described below.

\smallskip
\noindent\emph{Implementation}.
\ours{} is implemented on top of Z3~\cite{z32008}. The evaluated system incorporates both specialization methods alongside existing projection, caching, and bounded-search optimizations. In the ablation study, these existing components are held fixed to isolate the contribution of each specialization method.

All solver comparisons are conducted on a shared, dual-socket AMD EPYC 9654 server with 192 physical cores. Each solver invocation is allocated four physical cores, a 600-second wall-clock timeout, and a 30.72\,GB memory limit. We record a single runtime measurement for each solver--instance pair.\footnote{The full-system measurements in Table~\ref{tab:overall} are used as the common reference throughout. Some baselines and the ablated configurations were measured in separate runs under the same resource limits.} Results for the 60- and 300-second cutoffs are derived from the same 600-second execution, without restarting the solver. Reported runtimes cover the entire invocation, including preprocessing and termination overhead.

\subsection{Metrics}
\label{sec:metrics}

For a set of $N$ instances and cutoff $T$, let $t_A(i)$ be the
end-to-end wall-clock runtime of solver $A$ on instance $i$.
An instance counts as solved when a conclusive answer passes the resource and answer checks.\footnote{Answers are compared with a fixed reference map. \ours{} and its variants receive credit only for supported answers; baselines may also receive credit on unknown-status inputs that pass the remaining checks. Conflicting SAT/UNSAT answers invalidate the experiment.}

\smallskip
\noindent\emph{Solved instances and PAR2.}
Let $S_{A,T}$ contain the instances solved by $A$ within $T$. The solved count is $|S_{A,T}|$. PAR2 is the mean penalized runtime over all $N$ instances:
\begin{equation}
\operatorname{PAR2}_T(A)
=\frac{1}{N}\left(
\sum_{i\in S_{A,T}} t_A(i)
+2T\bigl(N-|S_{A,T}|\bigr)
\right).
\label{eq:par2}
\end{equation}
Unsolved instances, including timeouts and runs rejected by the checks, receive $2T$. Lower PAR2 is better. PAR2 is reported in seconds. Overall scores average all 11,229 instances, so each benchmark family is weighted in proportion
to its size. Scores and relative changes are computed before rounding.

\smallskip
\noindent\emph{Relative improvements.}
The solved-count difference from Z3 is
$\Delta_T(A)=|S_{A,T}|-|S_{\mathrm{Z3},T}|$. For a reference configuration $R$, the PAR2 reduction is
$100(1-\operatorname{PAR2}_T(A)/\operatorname{PAR2}_T(R))\%$.
Positive values indicate improvement; negative values indicate regression. Table~\ref{tab:overall} uses Z3 as the reference. For pairwise baseline comparisons and ablations, $A$ is \ours{} and $R$ is the corresponding baseline or removal variant.

\smallskip
\noindent\emph{Shared solves and mean speedup.}
For baseline $A$, let
$C_{A,T}=S_{A,T}\cap S_{\ours,T}$,
$U_{A,T}=S_{A,T}\setminus S_{\ours,T}$, and
$U_{\ours,T}=S_{\ours,T}\setminus S_{A,T}$.
In Table~\ref{tab:families}, the columns Both, Only B, and Only S report their respective sizes. The net solved-count gain of \ours{} is $|U_{\ours,T}|-|U_{A,T}|$.

For each $i\in C_{A,T}$, the speedup is $t_A(i)/t_{\ours}(i)$.
We report its arithmetic mean:
\begin{equation}
 \operatorname{Speedup}_{A,T}
 =\frac{1}{|C_{A,T}|}
   \sum_{i\in C_{A,T}}\frac{t_A(i)}{t_{\ours}(i)}.
 \label{eq:common-time}
\end{equation}
Values above $1\times$ favor \ours{}; every shared instance, including slowdowns, receives equal weight; runtimes are not clipped. Large individual ratios can dominate the mean, which describes neither typical nor total runtime. Means on different shared sets cannot rank baselines.
Figure~\ref{fig:common-families} labels the count as $n=|C_{A,T}|$ and the mean as $r=\operatorname{Speedup}_{A,T}$. Displayed values are rounded after aggregation.

\subsection{Performance Comparison}\label{sec:performance}

\subsubsection{Overall Performance}
Table~\ref{tab:overall} summarizes the results across the five benchmark families and three time limits. In total, \ours{} achieves the highest overall solved
count and the lowest overall PAR2 among the six solvers. It solves 11,057, 11,070, and 11,073 instances at 60, 300, and 600 seconds, respectively.
The advantage appears already under the shortest time limit. Within 60 seconds, \ours{} solves 11,057 instances, exceeding the best baseline result even at 600 seconds (10,935 instances). At 600 seconds, \ours{} further solves 138--423 more instances than
the five baselines.
More significant improvements are observed on the PAR2 metric.
Compared with Z3-alpha and Z3-GEX, \ours{} reduces
aggregate PAR2 by 48.25--55.74\%; the reductions against Z3, Yices2, and cvc5 range from 67.53\% to 75.62\%.

Overall, the improvement is not confined to reducing runtime on easy instances: \ours{} reaches a strictly larger portion of the benchmark set while also obtaining the lowest overall PAR2.

\begin{table}[t]
 \centering\small
  \caption{Solved instances and mean PAR2 (seconds) by dataset and cutoff.
 $\Delta$ and Red.(\%) are the solved-count difference and PAR2 reduction
 relative to Z3, computed from unrounded scores. Negative values indicate
 regressions; bold marks all best ties.}
 \label{tab:overall}
 \setlength{\tabcolsep}{1.2pt}
\begin{tabular}{@{}llrrrr@{\hspace{4pt}}rrrr@{\hspace{4pt}}rrrr@{}}
\toprule
 & & \multicolumn{4}{c}{60\,s} & \multicolumn{4}{c}{300\,s} & \multicolumn{4}{c}{600\,s} \\
\cmidrule(lr){3-6}\cmidrule(lr){7-10}\cmidrule(lr){11-14}
Dataset & Method & Solved & $\Delta$ & PAR2 & Red.(\%) & Solved & $\Delta$ & PAR2 & Red.(\%) & Solved & $\Delta$ & PAR2 & Red.(\%) \\
\midrule
\multirow{6}{*}{\shortstack[l]{meti-\\tarski}} & Z3 & 6\,980 & 0 & 0.54 & 0.00 & 6\,987 & 0 & 1.85 & 0.00 & 6\,991 & 0 & 3.02 & 0.00 \\
 & Z3-GEX & 6\,984 & +4 & 0.79 & \(-45.57\) & 6\,984 & \(-3\) & 2.30 & \(-24.15\) & 6\,993 & +2 & 3.15 & \(-4.45\) \\
 & Z3-alpha & \textbf{7\,002} & \textbf{+22} & 0.23 & 58.10 & 7\,003 & +16 & 0.43 & 76.90 & 7\,003 & +12 & 0.68 & 77.34 \\
 & Yices2 & 6\,949 & \(-31\) & 1.06 & \(-94.49\) & 6\,959 & \(-28\) & 4.31 & \(-132.88\) & 6\,960 & \(-31\) & 8.22 & \(-172.05\) \\
 & cvc5 & 6\,935 & \(-45\) & 1.35 & \(-149.25\) & 6\,941 & \(-46\) & 5.81 & \(-213.99\) & 6\,942 & \(-49\) & 11.26 & \(-273.02\) \\
 & \ours & \textbf{7\,002} & \textbf{+22} & \textbf{0.13} & \textbf{75.72} & \textbf{7\,004} & \textbf{+17} & \textbf{0.27} & \textbf{85.15} & \textbf{7\,004} & \textbf{+13} & \textbf{0.45} & \textbf{85.23} \\
\midrule
\multirow{6}{*}{hycomp} & Z3 & 2\,562 & 0 & 11.24 & 0.00 & 2\,568 & 0 & 43.38 & 0.00 & 2\,569 & 0 & 83.17 & 0.00 \\
 & Z3-GEX & 2\,614 & +52 & 6.51 & 42.07 & 2\,616 & +48 & 30.26 & 30.24 & 2\,619 & +50 & 59.09 & 28.96 \\
 & Z3-alpha & 2\,610 & +48 & 7.82 & 30.44 & 2\,616 & +48 & 31.57 & 27.22 & 2\,618 & +49 & 60.69 & 27.03 \\
 & Yices2 & 2\,531 & \(-31\) & 9.73 & 13.49 & 2\,537 & \(-31\) & 47.27 & \(-8.98\) & 2\,546 & \(-23\) & 91.62 & \(-10.16\) \\
 & cvc5 & 2\,453 & \(-109\) & 13.32 & \(-18.42\) & 2\,460 & \(-108\) & 64.37 & \(-48.41\) & 2\,461 & \(-108\) & 127.73 & \(-53.57\) \\
 & \ours & \textbf{2\,618} & \textbf{+56} & \textbf{6.30} & \textbf{43.97} & \textbf{2\,619} & \textbf{+51} & \textbf{29.49} & \textbf{32.00} & \textbf{2\,620} & \textbf{+51} & \textbf{58.24} & \textbf{29.98} \\
\midrule
\multirow{6}{*}{\shortstack[l]{Lasso\\Ranker}} & Z3 & 620 & 0 & 46.98 & 0.00 & 738 & 0 & 95.19 & 0.00 & 749 & 0 & 144.99 & 0.00 \\
 & Z3-GEX & 743 & +123 & 14.57 & 68.98 & 778 & +40 & 39.73 & 58.26 & 785 & +36 & 64.84 & 55.28 \\
 & Z3-alpha & 729 & +109 & 21.79 & 53.63 & 763 & +25 & 56.02 & 41.14 & 773 & +24 & 89.00 & 38.61 \\
 & Yices2 & 572 & \(-48\) & 41.50 & 11.66 & 627 & \(-111\) & 155.45 & \(-63.30\) & 645 & \(-104\) & 279.77 & \(-92.96\) \\
 & cvc5 & 646 & +26 & 32.87 & 30.04 & 713 & \(-25\) & 95.61 & \(-0.44\) & 731 & \(-18\) & 157.20 & \(-8.42\) \\
 & \ours & \textbf{788} & \textbf{+168} & \textbf{10.21} & \textbf{78.28} & \textbf{798} & \textbf{+60} & \textbf{23.53} & \textbf{75.28} & \textbf{800} & \textbf{+51} & \textbf{38.58} & \textbf{73.39} \\
\midrule
\multirow{6}{*}{MBO} & Z3 & 142 & 0 & 89.86 & 0.00 & 210 & 0 & 315.50 & 0.00 & 210 & 0 & 604.39 & 0.00 \\
 & Z3-GEX & 237 & +95 & 53.99 & 39.92 & 294 & +84 & 181.10 & 42.60 & 295 & +85 & 343.33 & 43.19 \\
 & Z3-alpha & 287 & +145 & 48.09 & 46.48 & 294 & +84 & 179.15 & 43.22 & 294 & +84 & 343.59 & 43.15 \\
 & Yices2 & 285 & +143 & 35.59 & 60.40 & 285 & +75 & 177.81 & 43.64 & 285 & +75 & 355.59 & 41.17 \\
 & cvc5 & 285 & +143 & 36.71 & 59.15 & 285 & +75 & 178.93 & 43.29 & 285 & +75 & 356.71 & 40.98 \\
 & \ours & \textbf{405} & \textbf{+263} & \textbf{0.16} & \textbf{99.82} & \textbf{405} & \textbf{+195} & \textbf{0.16} & \textbf{99.95} & \textbf{405} & \textbf{+195} & \textbf{0.16} & \textbf{99.97} \\
\midrule
\multirow{6}{*}{Pine} & Z3 & 241 & 0 & 2.33 & 0.00 & 242 & 0 & 8.33 & 0.00 & 242 & 0 & 15.68 & 0.00 \\
 & Z3-GEX & 243 & +2 & 1.56 & 33.13 & 243 & +1 & 5.47 & 34.31 & 243 & +1 & 10.37 & 33.85 \\
 & Z3-alpha & \textbf{244} & \textbf{+3} & 1.08 & 53.52 & \textbf{244} & \textbf{+2} & 3.04 & 63.51 & \textbf{244} & \textbf{+2} & 5.49 & 64.99 \\
 & Yices2 & \textbf{244} & \textbf{+3} & \textbf{0.67} & \textbf{71.29} & \textbf{244} & \textbf{+2} & \textbf{2.63} & \textbf{68.47} & \textbf{244} & \textbf{+2} & \textbf{5.08} & \textbf{67.63} \\
 & cvc5 & 230 & \(-11\) & 7.64 & \(-228.41\) & 231 & \(-11\) & 35.03 & \(-320.38\) & 231 & \(-11\) & 69.32 & \(-342.07\) \\
 & \ours & \textbf{244} & \textbf{+3} & 0.73 & 68.58 & \textbf{244} & \textbf{+2} & 2.69 & 67.72 & \textbf{244} & \textbf{+2} & 5.14 & 67.22 \\
\midrule[\heavyrulewidth]
\multirow{6}{*}{Overall} & Z3 & 10\,545 & 0 & 9.82 & 0.00 & 10\,745 & 0 & 30.31 & 0.00 & 10\,761 & 0 & 55.01 & 0.00 \\
 & Z3-GEX & 10\,821 & +276 & 5.14 & 47.70 & 10\,915 & +170 & 18.40 & 39.27 & 10\,935 & +174 & 33.80 & 38.56 \\
 & Z3-alpha & 10\,872 & +327 & 5.41 & 44.92 & 10\,920 & +175 & 18.63 & 38.54 & 10\,932 & +171 & 34.32 & 37.61 \\
 & Yices2 & 10\,581 & +36 & 7.38 & 24.91 & 10\,652 & \(-93\) & 32.11 & \(-5.95\) & 10\,680 & \(-81\) & 60.97 & \(-10.84\) \\
 & cvc5 & 10\,549 & +4 & 8.00 & 18.53 & 10\,630 & \(-115\) & 33.61 & \(-10.90\) & 10\,650 & \(-111\) & 64.20 & \(-16.71\) \\
 & \ours & \textbf{11\,057} & \textbf{+512} & \textbf{2.39} & \textbf{75.62} & \textbf{11\,070} & \textbf{+325} & \textbf{9.18} & \textbf{69.69} & \textbf{11\,073} & \textbf{+312} & \textbf{17.49} & \textbf{68.21} \\
\bottomrule
\end{tabular}
\end{table}

\begin{table}[t]
 \centering\small
  \caption{Mean speedup and solved-set overlap by dataset and cutoff.
`Both' counts instances solved by both the baseline and \ours{};
`Only B' counts instances solved by the baseline but not by \ours{}; `Only S' counts instances solved by \ours{} but not by the baseline.}
 \label{tab:families}
 \setlength{\tabcolsep}{2.5pt}
\begin{tabular}{@{}llrrrr@{\hspace{8pt}}rrrr@{\hspace{8pt}}rrrr@{}}
\toprule
\multirow{3}{*}{Baseline} & \multirow{3}{*}{Dataset} & \multicolumn{4}{c}{60 s} & \multicolumn{4}{c}{300 s} & \multicolumn{4}{c}{600 s} \\
\cmidrule(lr){3-6}\cmidrule(lr){7-10}\cmidrule(lr){11-14}
 & & \multirow{2}{*}{Speedup} & \multirow{2}{*}{Both} & \multicolumn{2}{c}{Only} & \multirow{2}{*}{Speedup} & \multirow{2}{*}{Both} & \multicolumn{2}{c}{Only} & \multirow{2}{*}{Speedup} & \multirow{2}{*}{Both} & \multicolumn{2}{c}{Only} \\
\cmidrule(lr){5-6}\cmidrule(lr){9-10}\cmidrule(lr){13-14}
 & &  & & B & S &  & & B & S &  & & B & S \\
\midrule
\multirow{6}{*}{Z3} & meti-tarski & $1.42\times$ & 6\,979 & 1 & 23 & $3.06\times$ & 6\,987 & 0 & 17 & $6.37\times$ & 6\,991 & 0 & 13 \\
 & hycomp & $5.94\times$ & 2\,557 & 5 & 61 & $5.96\times$ & 2\,562 & 6 & 57 & $6.01\times$ & 2\,563 & 6 & 57 \\
 & LassoRanker & $17.59\times$ & 620 & 0 & 168 & $17.47\times$ & 738 & 0 & 60 & $17.46\times$ & 749 & 0 & 51 \\
 & MBO & $588.88\times$ & 142 & 0 & 263 & $796.00\times$ & 210 & 0 & 195 & $796.00\times$ & 210 & 0 & 195 \\
 & Pine & $2.99\times$ & 241 & 0 & 3 & $3.09\times$ & 242 & 0 & 2 & $3.09\times$ & 242 & 0 & 2 \\
\cmidrule(lr){2-14}
 & \textbf{Overall} & $11.42\times$ & 10\,539 & 6 & 518 & $20.25\times$ & 10\,739 & 6 & 331 & $22.40\times$ & 10\,755 & 6 & 318 \\
\midrule
\multirow{6}{*}{Z3-GEX} & meti-tarski & $7.88\times$ & 6\,981 & 3 & 21 & $7.87\times$ & 6\,983 & 1 & 21 & $15.38\times$ & 6\,992 & 1 & 12 \\
 & hycomp & $5.33\times$ & 2\,606 & 8 & 12 & $5.33\times$ & 2\,607 & 9 & 12 & $5.33\times$ & 2\,609 & 10 & 11 \\
 & LassoRanker & $1.00\times{}$ & 743 & 0 & 45 & $1.07\times$ & 778 & 0 & 20 & $1.13\times$ & 784 & 1 & 16 \\
 & MBO & $71.91\times$ & 237 & 0 & 168 & $187.22\times$ & 294 & 0 & 111 & $195.29\times$ & 295 & 0 & 110 \\
 & Pine & $9.10\times$ & 243 & 0 & 1 & $9.10\times$ & 243 & 0 & 1 & $9.10\times$ & 243 & 0 & 1 \\
\cmidrule(lr){2-14}
 & \textbf{Overall} & $8.22\times$ & 10\,810 & 11 & 247 & $11.64\times$ & 10\,905 & 10 & 165 & $16.67\times$ & 10\,923 & 12 & 150 \\
\midrule
\multirow{6}{*}{Z3-alpha} & meti-tarski & $2.53\times$ & 7\,000 & 2 & 2 & $2.54\times$ & 7\,002 & 1 & 2 & $2.54\times$ & 7\,002 & 1 & 2 \\
 & hycomp & $3.77\times$ & 2\,598 & 12 & 20 & $3.88\times$ & 2\,601 & 15 & 18 & $4.13\times$ & 2\,603 & 15 & 17 \\
 & LassoRanker & $5.71\times$ & 729 & 0 & 59 & $5.72\times$ & 761 & 2 & 37 & $5.78\times$ & 771 & 2 & 29 \\
 & MBO & $192.79\times$ & 287 & 0 & 118 & $201.95\times$ & 294 & 0 & 111 & $201.95\times$ & 294 & 0 & 111 \\
 & Pine & $4.60\times$ & 244 & 0 & 0 & $4.60\times$ & 244 & 0 & 0 & $4.60\times$ & 244 & 0 & 0 \\
\cmidrule(lr){2-14}
 & \textbf{Overall} & $8.11\times$ & 10\,858 & 14 & 199 & $8.51\times$ & 10\,902 & 18 & 168 & $8.57\times$ & 10\,914 & 18 & 159 \\
\midrule
\multirow{6}{*}{Yices2} & meti-tarski & $0.92\times{}$ & 6\,947 & 2 & 55 & $1.62\times$ & 6\,957 & 2 & 47 & $2.57\times$ & 6\,958 & 2 & 46 \\
 & hycomp & $0.74\times{}$ & 2\,524 & 7 & 94 & $3.20\times$ & 2\,530 & 7 & 89 & $12.99\times$ & 2\,537 & 9 & 83 \\
 & LassoRanker & $3.65\times$ & 569 & 3 & 219 & $6.73\times$ & 626 & 1 & 172 & $8.82\times$ & 642 & 3 & 158 \\
 & MBO & $0.57\times{}$ & 285 & 0 & 120 & $0.57\times{}$ & 285 & 0 & 120 & $0.57\times{}$ & 285 & 0 & 120 \\
 & Pine & $1.11\times$ & 243 & 1 & 1 & $1.11\times$ & 243 & 1 & 1 & $1.11\times$ & 243 & 1 & 1 \\
\cmidrule(lr){2-14}
 & \textbf{Overall} & $1.02\times$ & 10\,568 & 13 & 489 & $2.25\times$ & 10\,641 & 11 & 429 & $5.34\times$ & 10\,665 & 15 & 408 \\
\midrule
\multirow{6}{*}{cvc5} & meti-tarski & $1.74\times$ & 6\,934 & 1 & 68 & $3.97\times$ & 6\,940 & 1 & 64 & $4.27\times$ & 6\,941 & 1 & 63 \\
 & hycomp & $2.26\times$ & 2\,453 & 0 & 165 & $4.52\times$ & 2\,460 & 0 & 159 & $4.55\times$ & 2\,461 & 0 & 159 \\
 & LassoRanker & $3.70\times$ & 642 & 4 & 146 & $7.30\times$ & 711 & 2 & 87 & $7.92\times$ & 730 & 1 & 70 \\
 & MBO & $14.18\times$ & 285 & 0 & 120 & $14.18\times$ & 285 & 0 & 120 & $14.18\times$ & 285 & 0 & 120 \\
 & Pine & $4.32\times$ & 230 & 0 & 14 & $9.98\times$ & 231 & 0 & 13 & $9.98\times$ & 231 & 0 & 13 \\
\cmidrule(lr){2-14}
 & \textbf{Overall} & $2.37\times$ & 10\,544 & 5 & 513 & $4.72\times$ & 10\,627 & 3 & 443 & $4.98\times$ & 10\,648 & 2 & 425 \\
\bottomrule
\end{tabular}
\end{table}

\subsubsection{Performance by Benchmarks}

The overall advantage is also reflected at the benchmark-family level. Across all three cutoffs, \ours{} attains the highest solved count, including ties, on every family. It achieves the lowest mean PAR2 on four of the five families; Pine is the only exception, where Yices2 is marginally faster while solving the same number of instances.

The strongest result occurs on MBO. At 600 seconds, \ours{} solves all 405 instances, whereas the strongest baseline, Z3-GEX, only solves 295. The corresponding mean PAR2 is 0.16 seconds for \ours{}, compared with 343.33--604.39 seconds for the baselines. This is not merely a runtime improvement on a shared solved set: relative to the five baselines, \ours{} solves 110--195 additional MBO instances. Although MBO accounts for only 3.6\% of the full benchmark set, it therefore contributes substantially to the overall coverage gain.

The improvement is not restricted to MBO. On LassoRanker, \ours{} solves 800 of 821 instances within 600 seconds, compared with 645--785 for the baselines. Its mean PAR2 is 38.58 seconds, against 64.84--279.77 seconds for the other solvers. Z3-GEX, the strongest baseline, solves 15 fewer instances and has 68\% higher mean PAR2 than \ours{} on this dataset.

The family-level results reveal two different sources of improvement. On MBO and LassoRanker, the main effect is increased coverage:
\ours{} solves substantially more instances than the strongest baseline. On meti-tarski, by contrast, coverage is already close to
saturation for all strong solvers. At 600 seconds, \ours{} solves 7,004 of 7,006 instances, only one more than Z3-alpha, but reduces
mean PAR2 from 0.68 to 0.45 seconds. Thus, the benefit is not confined to instances beyond the reach of the baselines; it also appears as lower runtime when little additional coverage remains. These gains already appear at the 60-second cutoff: \ours{} solves all 405 MBO instances and 788 LassoRanker instances, compared with at most 287 and 743, respectively, for the baselines.

On hycomp, the remaining differences are smaller: at 600 seconds, \ours{} solves 2,620 instances, compared with 2,619 for Z3-GEX,
and reduces mean PAR2 from 59.09 to 58.24 seconds. Pine is the only family on which \ours{} does not obtain the lowest PAR2. \ours{},
Z3-alpha, and Yices2 each solve 244 of the 245 instances, while Yices2 records a slightly lower mean PAR2 (5.08 versus 5.14 seconds).

\subsection{Coverage and Runtime on Shared Instances}
The overall results establish the advantage of \ours{} in solved counts and PAR2, but do not distinguish additional solves from runtime improvements on shared instances. We examine these two aspects separately using solved-set overlap and per-instance speedups, as shown in
Table~\ref{tab:families}.

\smallskip
\noindent\emph{Solved-set overlaps.}
The modest net gains on hycomp hide substantial differences in the sets of solved instances. At the 600-second cutoff, \ours{} solves 11 instances not solved by Z3-GEX, while Z3-GEX solves 10 instances missed by \ours{}. The corresponding counts against Z3-alpha are 17 and 15, respectively. On Pine, despite identical solved counts, \ours{} and Yices2 share 243 solved instances, with each solver exclusively solving one additional instance. In contrast, on MBO, the solved set of \ours{} contains that of every baseline at all three cutoffs.

These observations illustrate the limits of general nonlinear fallback: retaining access to general nonlinear solving does not ensure that \ours{} solves every instance handled by a baseline within the same time limit. Unsuccessful specialization attempts consume time that would otherwise be available for fallback solving, potentially affecting the set of solved instances. %

\begin{figure}[t]
 \centering
 \begingroup
\newsavebox{\RuntimePlotBox}
\newsavebox{\RuntimeSymbolBox}
\newsavebox{\RuntimeBatchBox}
\def\RuntimeSymbol#1#2#3{%
  \sbox{\RuntimeSymbolBox}{%
    \begin{tikzpicture}[x=1bp,y=1bp]
      \path[use as bounding box] (-2,-2) rectangle (2,2);
      \fill[#2] #3;
    \end{tikzpicture}}%
  \immediate\pdfxform\RuntimeSymbolBox
  \edef#1{\the\pdflastxform}}
\def\PlotPt#1,#2;{%
  \hbox to 0pt{\kern#1bp\raise#2bp\hbox{\pdfrefxform\CurrentSymbol}\hss}%
  \ignorespaces}
\def\PlotGroup#1#2{%
  \let\CurrentSymbol#1%
  \setbox\RuntimeBatchBox=\hbox to118bp{\ignorespaces#2\hss}%
  \ht\RuntimeBatchBox=118bp\dp\RuntimeBatchBox=0pt
  \immediate\pdfxform\RuntimeBatchBox
  \edef\CurrentBatch{\the\pdflastxform}%
  \pgftext[base,left,at={\pgfpoint{-2bp}{-2bp}}]{\pdfrefxform\CurrentBatch}}
\def\PlotLabel#1#2#3{\resizebox{#1bp}{#2bp}{\normalfont\sffamily #3}}
\definecolor{groupmetitarski}{HTML}{777777}
\RuntimeSymbol{\symbolmetitarski}{groupmetitarski}{(0,0) circle[radius=1.224745bp]}
\definecolor{grouphycomp}{HTML}{0072B2}
\RuntimeSymbol{\symbolhycomp}{grouphycomp}{(-1.224745,-1.224745) rectangle (1.224745,1.224745)}
\definecolor{groupLassoRanker}{HTML}{E69F00}
\RuntimeSymbol{\symbolLassoRanker}{groupLassoRanker}{(0,1.224745)--(-1.224745,-1.224745)--(1.224745,-1.224745)--cycle}
\definecolor{groupMBO}{HTML}{009E73}
\RuntimeSymbol{\symbolMBO}{groupMBO}{(0,-1.732051)--(1.732051,0)--(0,1.732051)--(-1.732051,0)--cycle}
\definecolor{groupPine}{HTML}{CC79A7}
\RuntimeSymbol{\symbolPine}{groupPine}{(0,-1.224745)--(1.224745,1.224745)--(-1.224745,1.224745)--cycle}
\begin{lrbox}{\RuntimePlotBox}%
%
\end{lrbox}%
\resizebox{0.84\linewidth}{!}{\usebox{\RuntimePlotBox}}%
\endgroup
 \caption{All shared solves within 600 seconds, with baseline time on
 the horizontal axis and \ours{} time on the vertical axis (log scales).
 Points below the diagonal favor \ours{}; those above favor the baseline.
 Colors and shapes identify datasets; $n$ is the number of shared solves
 and $r$ is their mean speedup.}
 \Description{Five logarithmic scatter plots compare STEERER with Z3,
 Z3-GEX, Z3-alpha, Yices2, and cvc5 on their respective shared solves.
 Equal-time diagonals separate speedups and slowdowns. Colors and shapes
 distinguish the five benchmarks. Annotations give the shared-set
 size and the arithmetic mean of per-instance runtime ratios.}
 \label{fig:common-families}
\end{figure}
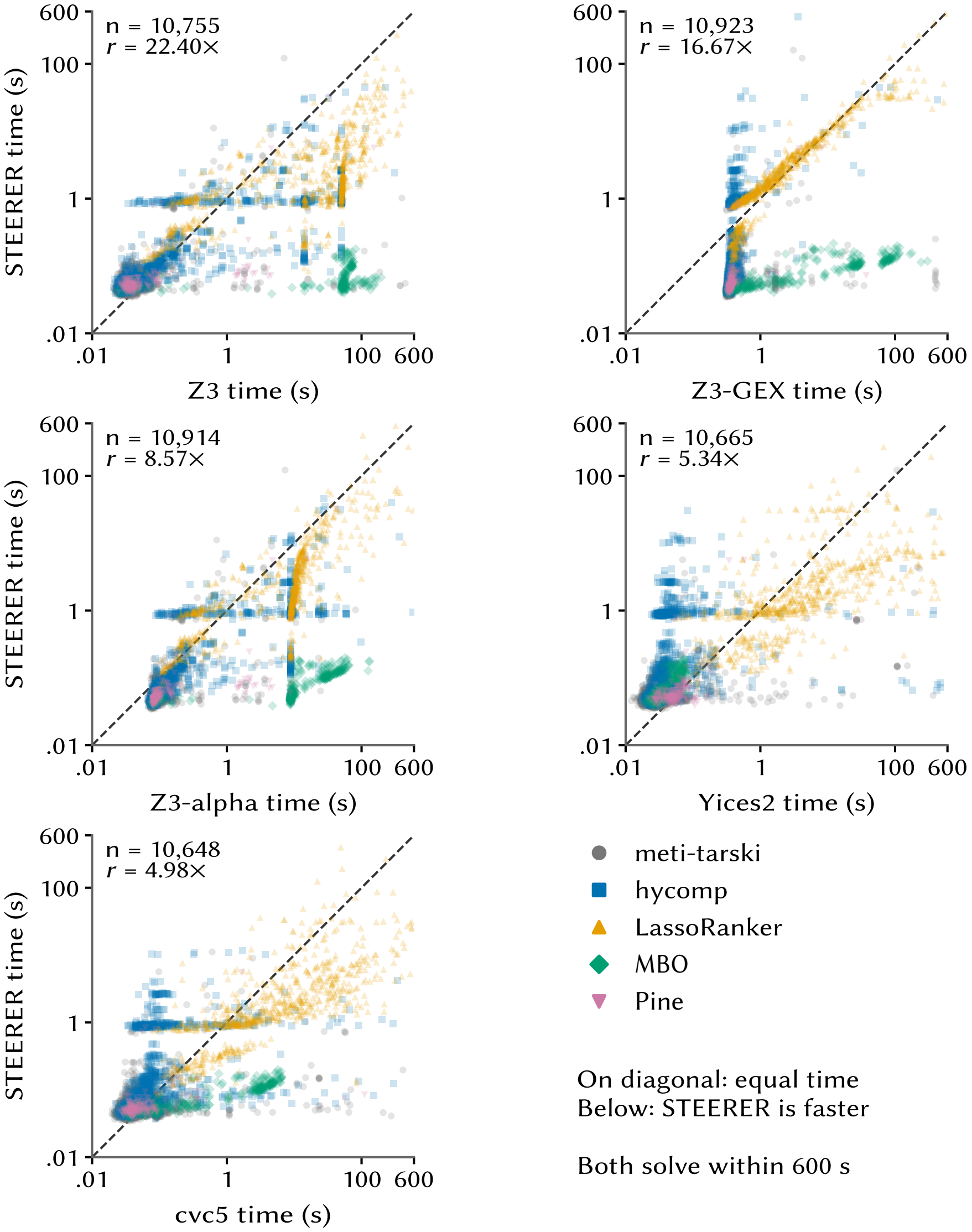

\smallskip
\noindent\emph{Runtime on shared solves.}
Table~\ref{tab:families} also shows the detailed speedups of commonly solved instances,
with Figure~\ref{fig:common-families} further visually comparing runtimes at 600 seconds time limit. In the latter, the mean speedups are $22.40\times$ against Z3, $16.67\times$ against Z3-GEX, $8.57\times$ against Z3-alpha, $5.34\times$ against Yices2,
and $4.98\times$ against cvc5. %
At 60 seconds, %
\ours{} does not achieve a speedup on every dataset.
For example, Yices2 has slight mean-speedup advantages on
meti-tarski and hycomp. %

On MBO, \ours{} and Yices2 exhibit different strengths. Yices2 employs MCSAT~\cite{mcsat2013,hader2025decision}, which integrates theory reasoning with conflict-driven search, whereas \ours{} can exploit the positive-domain, single-equation structure prevalent in this benchmark through specialized algebraic construction. Among the 285 instances solved by both solvers, the mean speedup is $0.57\times$, favoring Yices2. However, \ours{} solves all 405 instances, including 120 that Yices2 leaves unresolved. These additional solves substantially reduce PAR2. %

\subsection{Structural Analysis}
\label{sec:syntax-opportunities}

\smallskip
\noindent\emph{Recurring specialization patterns.}
The binary-domain check finds a necessarily binary real variable as a
direct factor of a nonlinear product in all 821 LassoRanker instances.
The positive-domain check matches the supported positive-domain,
single-equation form in 403 of the 405 MBO instances and one
meti-tarski instance.

Both checks are applied to the original formulas before solver
preprocessing. The positive-domain check covers only one of the input
forms handled by the algebraic constructor group; additional
structures may therefore arise after preprocessing or fall outside
this particular syntactic check.

\smallskip
\noindent\emph{Bounded whole-goal linearization.}
We run domain checking, product rewriting, and optional Booleanization
on all 821 LassoRanker formulas without invoking an arithmetic solver.
Within the fixed rewriting budget, product rewriting converts 744 of
the 821 LassoRanker instances (90.62\%) into complete \QFLRA{} goals.
Among these 744 goals, optional Booleanization completes on 735
(98.79\%) and supplies a model converter; the remaining nine retain
the valid Boolean--linear goal produced by product rewriting.
The other 77 instances reach the rewriting resource limit.

For 744 of the 821 formulas, the necessary domain constraints are
sufficient to eliminate nonlinear arithmetic from the complete goal.
The 77 budget-exhausted cases are not classified as inherently
non-linearizable.

Algebraic construction does not depend on successful whole-goal linearization and can instead return an exact model or refutation directly from suitable polynomial structure. Compared with the variant that disables algebraic construction, the full solver solves 111 more instances at 60 seconds and 110 more at 600 seconds, with overall PAR2 reductions of 33.11--40.20\%.

\subsection{Ablation Study}
\label{sec:ablation}
We compare the full solver against two ablated variants, each disabling one specialization method while retaining the other and keeping all remaining components unchanged. The variant \emph{w/o algebraic construction} disables the positive-domain, weighted, and sphere witness constructors, as well as the AM--GM refutation constructor, while retaining other default algebraic checks in Z3. The variant \emph{w/o domain-guided linearization} disables nonlinear product rewriting, optional Booleanization, and the associated linear-solver invocation.

\begin{table}[tbp]
\centering\small
\caption{Ablation study on the same benchmarks. Each w/o variant removes one procedure from \ours{} while keeping the other procedure and all remaining components unchanged. The highest solved count and lowest PAR2 in each column are in bold. All rows use the same ablation batch, separate from the baseline comparison.}
\label{tab:r370-conditional-components}
\setlength{\tabcolsep}{2.5pt}
\begin{tabular*}{\linewidth}{@{\extracolsep{\fill}}lrrrrrr@{}}
\toprule
Variant & \multicolumn{2}{c}{60 s} & \multicolumn{2}{c}{300 s} & \multicolumn{2}{c}{600 s} \\
\cmidrule(lr){2-3}\cmidrule(lr){4-5}\cmidrule(l){6-7}
& \#Solved & PAR2 & \#Solved & PAR2 & \#Solved & PAR2 \\
\midrule
\ours{} & \textbf{11\,058} & \textbf{2.38} & \textbf{11\,070} & \textbf{9.19} & \textbf{11\,073} & \textbf{17.49} \\
w/o algebraic construction & 10\,947 & 3.56 & 10\,960 & 15.06 & 10\,963 & 29.24 \\
w/o domain-guided linearization & 11\,016 & 2.69 & 11\,054 & 10.18 & 11\,058 & 19.27 \\
\bottomrule
\end{tabular*}

\end{table}

Compared with the corresponding ablated variants, algebraic construction reduces overall PAR2 by 33.11--40.20\%, while domain-guided linearization reduces it by 9.25--11.35\%. At 60 seconds, the full solver solves 111 and 42 additional instances over the variants without algebraic construction and domain-guided linearization, respectively; at 600 seconds, the corresponding gains are 110 and 15 instances.

The contribution of algebraic construction is stable across the tested time limits: increasing the cutoff from 60 to 600 seconds
changes its solved-count gain only from 111 to 110 instances. The gain from domain-guided linearization decreases from 42 to
15 instances as the cutoff increases, while its PAR2 advantage remains at 600 seconds.

The algebraic ablation jointly removes the positive-domain, weighted, and sphere witness constructors together with the
positivity-based refutation procedure. Its effect therefore reflects the constructor group as a whole rather than any single construction. The linearization ablation similarly removes product rewriting, optional Booleanization, and the associated linear-solver invocation. Since each ablation leaves the other specialization enabled, their effects are conditional and should not be added to explain the difference between \ours{} and unmodified Z3.

On hycomp, both ablated variants solve one additional instance at 60 seconds, and \ours{} has 0.566\% higher PAR2. At 300 and
600 seconds, all three configurations solve the same number of instances, with PAR2 differences of 0.107\% and 0.044\% against
\ours{}, respectively. On meti-tarski and Pine, the observed PAR2 regressions are at most 0.042\%.

\section{Related Work}
\label{sec:related}

\noindent\emph{Nonlinear SMT solving.}
NLSAT combines model search with algebraic conflict explanations derived from CAD projection~\cite{jovanovic2012solving}, while MCSAT extends model-based theory reasoning to a conflict-driven calculus~\cite{mcsat2013}. Cylindrical algebraic covering incrementally excludes infeasible regions around partial assignments~\cite{cac2021}, whereas cvc5 integrates covering-based reasoning with incremental linearization through an abstraction--refinement loop~\cite{kremer2022cooperating}.
Recent work has sought to improve algebraic reasoning and search efficiency within these frameworks. Levelwise cell construction selects projection polynomials incrementally, one variable level at a time~\cite{nalbach2024levelwise}. Introducing auxiliary linear polynomials can simplify cell construction, but at the cost of smaller cells~\cite{promies2025more}. \cite{wang2025improving} enhances NLSAT's decision-making through clause-level feasible-set look-ahead and branching guided by arithmetic propagation.
In contrast to these improvements to the underlying algebraic reasoning and search mechanisms, \ours{} introduces structure-specific procedures that either produce conclusive answers or transform suitable goals before further solving, without altering the underlying conflict-explanation or branching mechanisms.

\smallskip
\noindent\emph{Algebraic model construction.}
Subtropical real-root finding exploits the geometry of polynomial exponents to identify points at which a polynomial takes opposite signs, then constructs an exact root along the connecting line segment~\cite{sturm2015subtropical}. \cite{fontaine2017subtropical} extend this approach to conjunctions of polynomial inequalities, while \cite{nalbach2023subtropical} investigate subtropical techniques for polynomial equations and Boolean combinations of constraints in SMT solving. An alternative approach combines numerical sampling with subsequent symbolic verification to obtain NRA models~\cite{ni2023sampling}.
\ours{} builds on the established technique of affine root construction, introducing geometric pruning to rule out certain infeasible separation targets before direction search. Both direction search and endpoint growth are bounded, and every candidate assignment must satisfy the complete goal before it is accepted.

\smallskip
\noindent\emph{Positivity certificates.}
SAGE establishes signomial nonnegativity through sums of certificates based on the AM--GM inequality~\cite{sage2016}, while SONC certifies polynomial nonnegativity using sums of nonnegative circuit polynomials~\cite{sonc2016}. \cite{magron2023exactsonc} develop second-order cone formulations with symbolic recovery of exact nonnegativity certificates, including representations as sums of binomial squares.
In contrast to these general certificate-generation approaches, our refutation procedure targets a restricted class of monomial-weighted binomial-square identities over the positive orthant. Rather than relying on general conic optimization, it greedily allocates positive coefficients to cover negative terms within a fixed search budget. An accepted identity must establish strict positivity under necessary domain constraints of the goal, thereby refuting a polynomial equation that every satisfying assignment must obey. Although this restriction limits the range of certificates that can be discovered, it enables a bounded refutation attempt before invoking general nonlinear solving.

\smallskip
\noindent\emph{Finite-domain linearization and model recovery.}
\cite{borralleras2012linearization} propose a reduction of polynomial constraints to linear arithmetic through case analysis over finite integer/rational domains, introducing auxiliary variables for nonlinear monomials. Importantly, their approach does not require all factors in a product to be bounded. Our domain-guided linearization adapts this principle to binary-valued real variables identified from constraints entailed by the current goal. We invoke a linear backend only when the transformation eliminates all nonlinear arithmetic from the complete goal. Unlike the sufficient-condition encodings used in subtropical model search, our transformation preserves satisfiability in both directions.
Model reconstruction follows the established model-conversion framework for SMT preprocessing, including its treatment in incremental solving~\cite{bjorner2023incremental}. In \ours{}, model conversion additionally restores the original binary-valued real variables when they have been replaced by Boolean variables during linearization.

\smallskip
\noindent\emph{SMT strategy synthesis.}
SMT strategy synthesis aims to identify effective combinations of preprocessing tactics and decision procedures. FastSMT learns policies for tactic selection and synthesizes branching strategies from collected tactic sequences~\cite{fastsmt}. Z3-alpha employs layered and staged Monte Carlo tree search for strategy synthesis~\cite{lu2024z3alpha}, while SIRISMT integrates reinforcement-learning-guided exploration, tactic pruning, subsequence-based augmentation and strategy integration~\cite{z3siri}. Z3-GEX applies Go-Explore to discover effective sequences of Z3 tactics~\cite{smtcomp2026participants}. These approaches primarily improve solver performance by optimizing the selection and composition of existing tactics. In contrast, \ours{} focuses on developing new structure-specific solving procedures that construct exact answers or transform entire nonlinear real arithmetic formulas into Boolean--linear problems.

\section{Conclusion}
\label{sec:conclusion}

We presented \ours{}, an SMT solver that exploits the structural properties of \QFNRA{} formulas to reduce reliance on general nonlinear arithmetic reasoning. Our approach combines two complementary techniques, i.e., bounded algebraic construction
and domain-guided linearization,
both of which operate under bounded search budgets and enforce soundness conditions for the entire goal, with unresolved cases falling back to general nonlinear solving.
Across all three cutoffs, \ours{} achieves the highest overall solved
count and the lowest overall PAR2 among the six solvers. Notably, within
60 seconds it already solves more instances than any baseline does at
600 seconds, while reducing overall PAR2 by 48.25--75.62\%.
The experimental results highlight the benefits of combining structure-aware specialization with general-purpose nonlinear solving, rather than applying the same reasoning strategy to all nonlinear formulas.

\section*{AI Use}
OpenAI Codex agents assisted with implementation, experiment scripts, source inspection, mathematical arguments, data analysis and figures.
Answers and runtimes come from solver executions; large language models neither decide satisfiability nor judge answer correctness. %
\label{maintextend}

\clearpage
\newpage
\section*{Data-Availability Statement}
The artifact materials include our \ours{} implementation, build instructions, solver configurations, a benchmark manifest, and scripts for generating the tables and figures. We plan to submit the artifact for Artifact Evaluation if the paper is accepted. The materials have not yet been publicly deposited.

\end{document}